\RequirePackage[T1]{fontenc}
\documentclass[conference,10pt,letterpaper]{IEEEtran}
\usepackage{newtxtext,newtxmath}
\ifdefined\XeTeXtracingfonts\XeTeXtracingfonts=0\fi
\usepackage{cite}
\usepackage{booktabs,array,tabularx}
\usepackage[inline]{enumitem}
\usepackage{graphicx}
\usepackage{xcolor}
\usepackage{xspace}
\usepackage{tikz}
\usetikzlibrary{arrows.meta,positioning,fit,calc}
\newtheorem{definition}{Definition}
\usepackage{stfloats}
\usepackage{xurl}
\usepackage{subcaption}
\usepackage[hidelinks]{hyperref}
\hypersetup{ pdftitle={Demystifying Blockchain Application Attacks}, pdfauthor={}, pdfsubject={Empirical study of blockchain application attacks}, pdfkeywords={blockchain security, empirical study, incident reporting} }

\newcommand{\incidentCount}{2,050}
\newcommand{\datasetStartYear}{2012}
\newcommand{\datasetEndYear}{2026}
\newcommand{\xAccountCount}{30}
\newcommand{\incidentDatabaseCount}{5}
\newcommand{\totalRecordCount}{20,127}
\newcommand{\selectedRecordCount}{7,581}
\newcommand{\xPostCount}{13,304}
\newcommand{\selectedXPostCount}{4,396}
\newcommand{\defiHackLabsRecordCount}{867}
\newcommand{\defiHackLabsUniqueCount}{857}
\newcommand{\defiLlamaRecordCount}{1,252}
\newcommand{\defiLlamaUniqueCount}{888}
\newcommand{\defiFiRecordCount}{4,085}
\newcommand{\defiFiUniqueCount}{896}
\newcommand{\rektRecordCount}{319}
\newcommand{\rektUniqueCount}{279}
\newcommand{\blockSecRecordCount}{300}
\newcommand{\blockSecUniqueCount}{265}

\newcommand{\databaseCoveredCount}{1,456}
\newcommand{\databaseCoveredPercent}{71.02}
\newcommand{\xCoveredCount}{1,304}
\newcommand{\xCoveredPercent}{63.61}
\newcommand{\bothSourceFamiliesCount}{710}
\newcommand{\xOnlyCount}{594}
\newcommand{\exactlyOneSourceCount}{1,039}
\newcommand{\exactlyOneSourcePercent}{50.68}
\newcommand{\atLeastFiveSourceCount}{313}
\newcommand{\atLeastFiveSourcePercent}{15.27}
\newcommand{\sourceCount}{35}
\newcommand{\sourcesWithExclusiveIncidentCount}{33}

\newcommand{\defiLlamaCoveragePercent}{40.88}
\newcommand{\defiLlamaExclusiveCount}{167}
\newcommand{\defiHackLabsCoveragePercent}{41.27}
\newcommand{\defiHackLabsExclusiveCount}{211}
\newcommand{\defiFiCoveragePercent}{32.59}
\newcommand{\defiFiExclusiveCount}{115}
\newcommand{\blockSecCoveragePercent}{12.49}
\newcommand{\blockSecExclusiveCount}{8}
\newcommand{\rektCoveragePercent}{9.71}
\newcommand{\rektExclusiveCount}{5}
\newcommand{\defimonAlertsCoveragePercent}{13.61}

\newcommand{\rqOneMainnetChainCount}{106}
\newcommand{\rqOneDatedIncidentCount}{1,484}
\newcommand{\rqOnePeakYear}{2025}
\newcommand{\rqOnePeakCount}{335}
\newcommand{\rqOneCurrentYearObserved}{274}
\newcommand{\rqOneMissingTimeCount}{566}
\newcommand{\rqOneLossCount}{1,505}
\newcommand{\rqOneLossExcludedCount}{545}
\newcommand{\rqOneZeroLossCount}{4}
\newcommand{\rqOneLossFirstQuartile}{35,100}
\newcommand{\rqOneLossTotalUSD}{11,405,277,038}
\newcommand{\rqOneLossWholeBillions}{11}
\newcommand{\rqOneLossMedian}{200,000}
\newcommand{\rqOneLossThirdQuartile}{1,550,000}
\newcommand{\rqOneLossMaxMillion}{900}
\newcommand{\rqTwoPrimaryCount}{1,192}
\newcommand{\rqTwoNoPrimaryCount}{858}
\newcommand{\rqTwoMissingTimeCount}{187}
\newcommand{\rqTwoTemporalCount}{1,000}
\newcommand{\rqTwoFirstYear}{2020}
\newcommand{\rqTwoLastYear}{2026}
\newcommand{\rqTwoCategoryCount}{14}
\newcommand{\rqTwoBusinessLogicCount}{250}
\newcommand{\rqTwoBusinessLogicPercent}{21.0}
\newcommand{\rqTwoAccessControlCount}{238}
\newcommand{\rqTwoAccessControlPercent}{20.0}
\newcommand{\rqTwoOracleCount}{172}
\newcommand{\rqTwoOraclePercent}{14.4}
\newcommand{\rqTwoInputCount}{142}
\newcommand{\rqTwoInputPercent}{11.9}
\newcommand{\rqTwoBusinessEarlyPercent}{11.1}
\newcommand{\rqTwoBusinessLastPercent}{27.8}
\newcommand{\rqTwoAccessPeakPercent}{26.8}
\newcommand{\rqTwoAccessLastPercent}{18.7}
\newcommand{\rqTwoAccessEarlyPercent}{5.6}
\newcommand{\rqTwoOracleEarlyPercent}{38.9}
\newcommand{\rqTwoOracleLastPercent}{12.4}
\newcommand{\rqTwoReentrancyEarlyPercent}{27.8}
\newcommand{\rqTwoReentrancyLastPercent}{3.3}
\newcommand{\rqThreeIncidentCount}{2,050}
\newcommand{\rqThreeSourceObservedCount}{1,268}
\newcommand{\rqThreeDestinationObservedCount}{1,287}
\newcommand{\rqThreeFlashObservedCount}{716}
\newcommand{\rqThreeFlashNotObservedCount}{1,334}
\newcommand{\rqThreeFlashObservedLossCount}{550}
\newcommand{\rqThreeFlashNotObservedLossCount}{955}
\newcommand{\rqThreeSourceUnresolvedCount}{988}
\newcommand{\rqThreeSourceTornadoCashCount}{209}
\newcommand{\rqThreeSourceBinanceCount}{133}
\newcommand{\rqThreeSourceFixedFloatCount}{104}
\newcommand{\rqThreeDestinationUnresolvedCount}{1,051}
\newcommand{\rqThreeDestinationTornadoCashCount}{318}
\newcommand{\rqThreeDestinationFixedFloatCount}{33}
\newcommand{\rqThreeDestinationBinanceCount}{29}
\newcommand{\rqThreeFlashObservedLossQOneUsd}{24,050}
\newcommand{\rqThreeFlashObservedLossMedianUsd}{100,000}
\newcommand{\rqThreeFlashObservedLossQThreeUsd}{567,500}
\newcommand{\rqThreeFlashNotObservedLossQOneUsd}{52,338.50}
\newcommand{\rqThreeFlashNotObservedLossMedianUsd}{320,000}
\newcommand{\rqThreeFlashNotObservedLossQThreeUsd}{2,194,000}
\newcommand{\rqThreeFlashObservedPercent}{34.9}
\newcommand{\rqFourRangeClassifiedCount}{1,249}
\newcommand{\rqFourSingleApplicationCount}{248}
\newcommand{\rqFourSingleApplicationPercent}{19.9}
\newcommand{\rqFourCrossApplicationCount}{967}
\newcommand{\rqFourCrossApplicationPercent}{77.4}
\newcommand{\rqFourCrossChainCount}{34}
\newcommand{\rqFourCrossChainPercent}{2.7}
\newcommand{\rqFourCategoryCount}{3}
\newcommand{\rqFourUnknownCount}{778}
\newcommand{\rqFourInapplicableCount}{23}
\newcommand{\rqFiveCandidatePairCount}{951}
\newcommand{\rqFiveExcludedNegativeCount}{7}
\newcommand{\rqFivePairCount}{944}
\newcommand{\rqFiveFirstQuartileHours}{1.13}
\newcommand{\rqFiveThirdQuartileHours}{14.60}
\newcommand{\rqFiveWithinHourPercent}{23.0}
\newcommand{\rqFiveMedianHours}{4.39}
\newcommand{\rqFiveMeanDays}{12.06}
\newcommand{\rqFiveSampleSdDays}{84.70}
\newcommand{\rqFiveWithinDayPercent}{83.7}
\newcommand{\rqFiveLossPairCount}{810}
\newcommand{\rqFiveLowLossMedianHours}{7.58}
\newcommand{\rqFiveHighLossMedianHours}{1.89}
\newcommand{\rqFiveLossRho}{-0.122}
\newcommand{\rqFiveLossP}{0.00051}
\newcommand{\rqFiveDisplayedPairCount}{595}
\newcommand{\rqFiveInputMedianHours}{2.31}
\newcommand{\rqFiveAccessMedianHours}{5.85}

\newcommand{\razaIncidentCount}{260}

\newcommand{\rqOneAppPieCount}{1,401}

\newcommand{\rqTwoLossSelectedCount}{802}
\newcommand{\rqTwoLossEligibleCount}{636}
\newcommand{\rqTwoLossBusinessMedianK}{110}
\newcommand{\rqTwoLossAccessMedianK}{125}
\newcommand{\rqTwoLossOracleMedianK}{520}
\newcommand{\rqTwoLossInputMedianK}{318}

\newcommand{\rqOneActivityDays}{361}
\newcommand{\rqOnePositiveLossCount}{1,501}
\newcommand{\rqOneLognormalKs}{0.032}
\newcommand{\rqOneLognormalBootstrapP}{0.002}
\newcommand{\rqOneLoglogisticDeltaAic}{47.8}
\newcommand{\rqOneWeibullDeltaAic}{308.8}
\newcommand{\rqOneActivityEthereumCount}{129}
\newcommand{\rqOneActivityEthereumAddresses}{0.46}
\newcommand{\rqOneActivityBnbCount}{150}
\newcommand{\rqOneActivityBnbAddresses}{1.93}

\newcommand{\screeningExcludedRecordCount}{12,546}
\newcommand{\screeningAssignedRecordCount}{7,124}
\newcommand{\screeningUnresolvedRecordCount}{407}
\newcommand{\screeningMultiEventRecordCount}{50}
\newcommand{\screeningCandidateCount}{2,489}
\newcommand{\screeningFinalRecordCount}{6,081}
\newcommand{\screeningInvalidEvidenceReferenceXCount}{157}
\newcommand{\screeningInvalidEvidenceReferenceDatabaseCount}{0}
\newcommand{\screeningRejectMultiIncidentXCount}{148}
\newcommand{\screeningRejectMultiIncidentDatabaseCount}{15}
\newcommand{\screeningRejectNonBlockchainXCount}{262}
\newcommand{\screeningRejectNonBlockchainDatabaseCount}{0}
\newcommand{\screeningRejectNonIncidentXCount}{5,894}
\newcommand{\screeningRejectNonIncidentDatabaseCount}{0}
\newcommand{\screeningRejectRoundupXCount}{582}
\newcommand{\screeningRejectRoundupDatabaseCount}{0}
\newcommand{\screeningUncertainXCount}{320}
\newcommand{\screeningUncertainDatabaseCount}{0}
\newcommand{\screeningUnresolvedIdentityXCount}{384}
\newcommand{\screeningUnresolvedIdentityDatabaseCount}{23}
\newcommand{\screeningMemberExclusionCount}{1,043}
\newcommand{\screeningAllExcludedRecordCount}{14,046}
\newcommand{\screeningAllExcludedXCount}{10,055}
\newcommand{\screeningAllExcludedDatabaseCount}{3,991}
\newcommand{\screeningUnifiedFraudXCount}{310}
\newcommand{\screeningUnifiedFraudDatabaseCount}{3,082}
\newcommand{\screeningUnifiedCredentialsXCount}{363}
\newcommand{\screeningUnifiedCredentialsDatabaseCount}{326}
\newcommand{\screeningUnifiedSocialXCount}{840}
\newcommand{\screeningUnifiedSocialDatabaseCount}{138}
\newcommand{\screeningUnifiedInfrastructureXCount}{584}
\newcommand{\screeningUnifiedInfrastructureDatabaseCount}{349}
\newcommand{\screeningUnifiedChainXCount}{44}
\newcommand{\screeningUnifiedChainDatabaseCount}{24}
\newcommand{\screeningUnifiedNonattackXCount}{71}
\newcommand{\screeningUnifiedNonattackDatabaseCount}{5}
\newcommand{\screeningUnifiedUncertainXCount}{96}
\newcommand{\screeningUnifiedUncertainDatabaseCount}{29}
\newcommand{\xlogo}{\texorpdfstring{\ensuremath{\vvmathbb{X}}}{X}}
\newcommand{\etal}{et~al.\xspace}
\newcommand{\rqheading}[2]{\subsection{RQ#1: #2}\label{sec:rq#1}}
\newcommand{\resultslot}[2]{\par\smallskip\noindent
  \fbox{\begin{minipage}{\dimexpr\columnwidth-2\fboxsep-2\fboxrule\relax} \small\textbf{RQ#1 result.} #2
  \end{minipage}}\par\smallskip}

\title{Demystifying Blockchain Application Attacks}
\author{
    \IEEEauthorblockN{Rui Xi, Zehua Wang, and Karthik Pattabiraman}
    \IEEEauthorblockA{University of British Columbia\\
        \{\href{mailto:ruix@ece.ubc.ca}{ruix},
        \href{mailto:zwang@ece.ubc.ca}{zwang},
        \href{mailto:karthikp@ece.ubc.ca}{karthikp}\}@ece.ubc.ca}
}

\begin{document}
\maketitle

\begin{abstract}
Blockchain application attacks exploit weaknesses in financial services and their interactions.
However, existing studies analyze vulnerabilities, funding, and disclosure separately and rely on curated aggregators, so they cannot show how these aspects of an attack relate.
Further, many of these incidents are reported in non-traditional sources such as \xlogo{} accounts.
From \incidentDatabaseCount{} public databases and \xAccountCount{} \xlogo{} accounts, including those of reputable blockchain security vendors, we assembled a dataset of \incidentCount{} incidents with a combined reported loss of over \$\rqOneLossWholeBillions{} billion and linked their reports to transaction evidence.
To the best of our knowledge, this is the first study to link vulnerabilities, execution, funding sources and destinations, and public reporting within one incident dataset.
We find that attacks have shifted away from reentrancy and price oracle manipulation toward business-logic and access-control flaws, which are now the most common.
The median delay from an attack to its earliest \xlogo{} report is \rqFiveMedianHours{} hours.
Larger reported losses are weakly associated with shorter delays.
Attack transactions rely on shared exchanges, lending pools, and oracles. 
Tornado Cash is the most frequently named funding source and destination.
These findings inform vulnerability prevention, timely response, and detection across transactions and applications.
To support open science, we released our dataset at \textcolor{blue}{\url{https://rektdb.com/}} and deployed our workflow as a persistent worker to keep the dataset up to date.
\end{abstract}

\begin{IEEEkeywords}
Blockchain security, application attacks, \mbox{empirical study}, incident reporting
\end{IEEEkeywords}

\section{Introduction}
\label{sec:introduction}

Decentralized finance (DeFi) uses blockchain smart contracts to provide financial services without a centralized financial intermediary.
Public blockchains allow all participants to interact with these services, while composability connects contracts and protocols into larger applications.
These properties also widen the attack surface: attackers can exploit weaknesses in application logic or in assumptions about external interactions.
We study attacks that exploit vulnerabilities in blockchain applications, including DeFi services - these are called \emph{blockchain application attacks}.
We exclude private-key compromise, scams, rug pulls, and infrastructure attacks, which do not exploit flaws in application logic.

DeFi attacks and blockchain crime can result in  substantial financial consequences~\cite{zhou2023defi,carpentier2025crime}.
Recent work on reentrancy attacks~\cite{liu2025redux} shows that attackers shifted from single-function attacks toward cross-function attacks as defenses such as reentrancy guards were deployed.
In this paper, we perform a broader study of blockchain application attacks that connects victim vulnerabilities, attack execution, and their impact.

Existing empirical studies examine vulnerabilities, attack mechanisms, and financial harm~\cite{zhou2023defi,carpentier2025crime,raza2026blockchain}. However, there is no study that links victim vulnerabilities to interaction range, funding sources, fund destinations, and public-reporting delay.
Zhou \etal~\cite{zhou2023defi} study DeFi incidents on Ethereum and BNB Smart Chain, while Carpentier-Desjardins \etal~\cite{carpentier2025crime} examine a broader set of crimes that includes scams and centralized-finance events.
Both inventories end in 2022 and rely on curated aggregators for incident discovery.
In recent work, Raza \etal~\cite{raza2026blockchain} study blockchain exploits with reported losses of at least \$1 million and characterize losses across four risk domains, including smart contract vulnerabilities and private-key compromises.
In contrast, we study blockchain application attacks regardless of reported loss and extend the analysis to attack interaction range and public-reporting delay.
Interaction range identifies the context detectors must inspect, while public-reporting delay shows how quickly incident information becomes available to defenders.
Other recent work by Wang \etal~\cite{wang2026txray} use large language model (LLM) agents to reconstruct individual live attacks and measure how quickly they can be diagnosed after an alert; it explains single incidents in depth, whereas we measure patterns across incidents, including how long attacks take to become public.

We perform a large-scale empirical study to jointly characterize blockchain \emph{attack lifecycle and impact} within a single incident dataset, focusing on application attacks.
We define this scope through five dimensions: incident and loss distributions, victim vulnerabilities, attack interactions, funding and destinations, and public-reporting delay.
\emph{To the best of our knowledge, ours is the first study to link the vulnerability, execution, funding and fund destinations, and public disclosure of each application-level attack within one incident dataset.}

Public reporting on an attack typically unfolds through security alerts, incident-database entries, and postmortems~\cite{wang2026txray}.
Creating an analyzable incident dataset from these reports entails three challenges (refined as five objectives in Section~\ref{sec:background}).
First, because attacks surface across curated databases and non-traditional channels such as \xlogo{} alongside out-of-scope events, we must select reliable sources, cluster reports of the same incident, and anchor attack and publication timestamps.
Second, reports also vary in technical detail, while one exploit can span multiple applications and flashloans.
Finally, to compare incidents consistently, we must apply the same evidence rules to victim application type and vulnerability, attack interaction range, fund flows, and victim loss.

We define a three-step workflow to address these challenges  (Sections~\ref{sec:data} and~\ref{sec:results}).
First, we collected \totalRecordCount{} records from \incidentDatabaseCount{} incident databases and \xAccountCount{} \xlogo{} accounts from reputable blockchain security vendors, retained \selectedRecordCount{} records after screening, and clustered them into \incidentCount{} incidents using transaction hashes, attacker addresses, victim names, chains, dates, and explicit cross-references.
Second, we extended each incident with web reports and available contract source code, transaction traces, and receipts from services such as Sourcify, Etherscan, and QuickNode.
Third, we applied explicit evidence requirements and dual-author review to extract each feature, recording a feature as unknown when the evidence was insufficient.
Each step relies on public records and explicit rules, so the method can be reapplied as new reports appear.

\begin{figure}[!htb]
  \centering
  \definecolor{phaseblue}{HTML}{285F82}
  \begin{tikzpicture}[
    x=\columnwidth,y=-1pt,font=\normalfont\footnotesize,
    every node/.style={inner sep=0pt,outer sep=0pt,align=center},
    rq/.style={anchor=west,align=left},
    observation/.style={draw=phaseblue!70,fill=phaseblue!7,rounded corners=2pt,
      line width=.35pt,minimum width=.22\columnwidth,minimum height=22pt,
      inner xsep=1pt,inner ysep=2pt},
    rule/.style={draw=black!35,line width=.35pt},
    flow/.style={-{Stealth[length=3pt,width=3pt]},line width=.5pt}
  ]
  \begin{footnotesize}
  	
    \coordinate (before) at (.385,0);
    \coordinate (during) at (.630,0);
    \coordinate (after)  at (.875,0);
    \foreach \x in {.5075,.7525}
      \draw[rule,dashed] (\x,-6) -- (\x,173);
    \node[anchor=base] at (before) {Before the attack};
    \node[anchor=base] at (during) {During execution};
    \node[anchor=base] at (after)  {After the attack};
    \foreach \y in {9,41,73,105,137,173}
      \draw[rule] (.002,\y) -- (.998,\y);

    \node[rq] at (0,25) {\textbf{RQ1}\\Incident and loss\\distributions};
    \node[fill=black!5,minimum width=.73\columnwidth,minimum height=22pt]
      at (during |- 0,25) {Year, chain, victim type, and reported USD loss};

    \node[rq] at (0,57) {\textbf{RQ2}\\Victim\\vulnerability};
    \node[observation] (weakness) at (before |- 0,57) {Victim\\vulnerability};
    \node[observation] (constraint) at (during |- 0,57) {Failed\\constraint};
    \draw[flow] (weakness.east) -- (constraint.west);

    \node[rq] at (0,89) {\textbf{RQ3}\\Interaction range};
    \node[observation] at (during |- 0,89) {Interacted\\applications};

    \node[rq] at (0,121) {\textbf{RQ4}\\Funding and\\destinations};
    \node[observation] (funding) at (before |- 0,121) {Funding sources};
    \node[observation] (liquidity) at (during |- 0,121) {Flashloan?};
    \node[observation] (destinations) at (after |- 0,121) {Destinations};
    \draw[flow] (funding.east) -- (liquidity.west);
    \draw[flow] (liquidity.east) -- (destinations.west);

    \node[rq] at (0,155) {\textbf{RQ5}\\Public-reporting\\delay};
    \fill[white] (.52,140) rectangle (.99,169);
    \node at (during |- 0,146) {Attack timestamp};
    \node at (after  |- 0,146) {Earliest \xlogo{} report};
    \draw (during |- 0,151) -- (during |- 0,157);
    \draw[flow] (during |- 0,154) -- (after |- 0,154)
      node[midway,below=2pt] {Elapsed time};
       \end{footnotesize}
     
  \end{tikzpicture}
  \caption{Research questions across the phases of an attack.}
  \label{fig:incident-measurement-windows}
\end{figure}
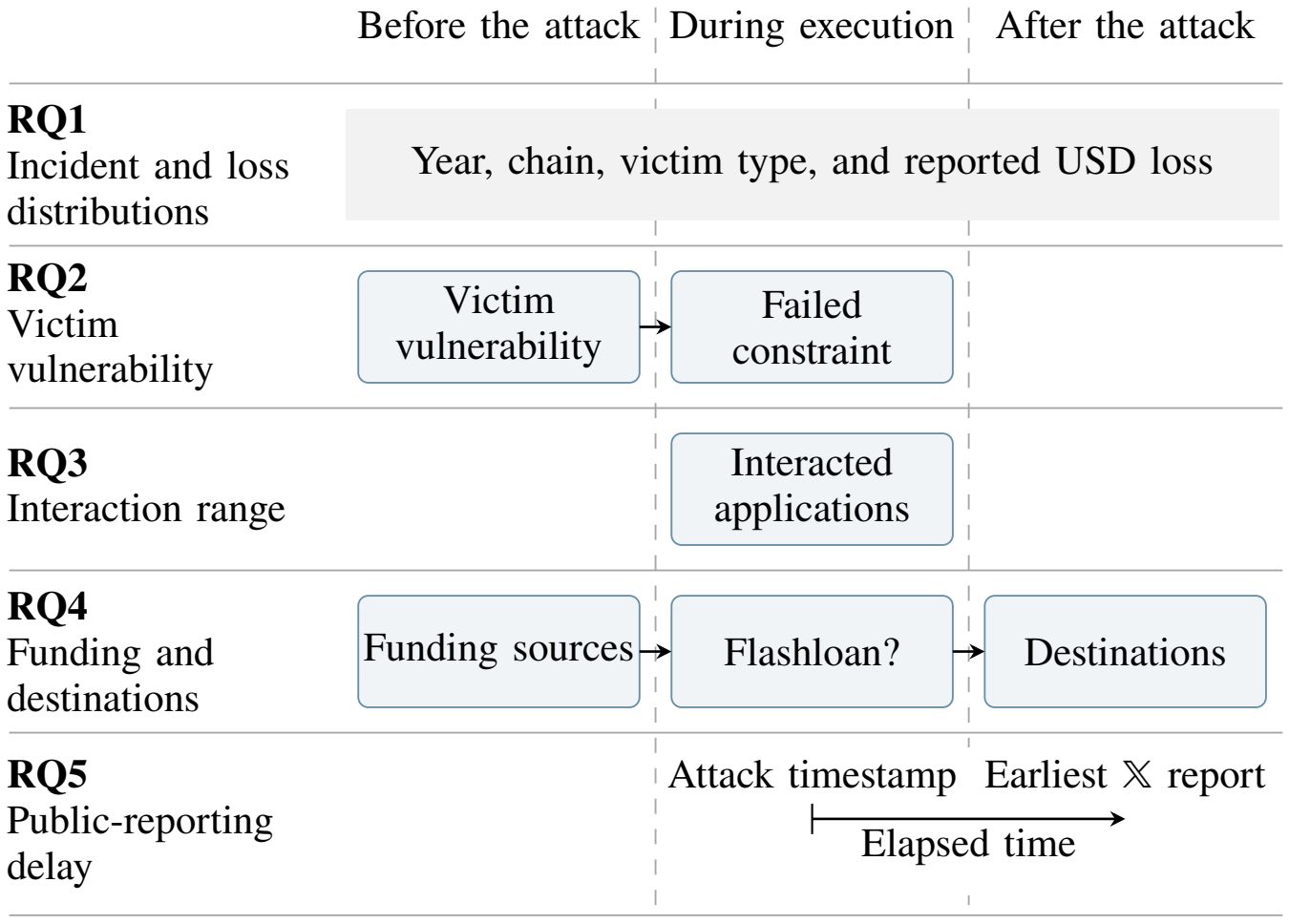

We structure our study around five research questions.  Fig.~\ref{fig:incident-measurement-windows} maps our research questions to the attack phases.
\begin{enumerate*}[label=\textbf{RQ\arabic*:}, itemjoin={{\enspace}}]
  \item Where are blockchain application attacks concentrated, and how large are their financial consequences?
  \item Which weaknesses make blockchain applications vulnerable to attack?
  \item How far do attacks extend across the blockchain application ecosystem?
  \item How do attackers obtain and move funds through the attack lifecycle?
  \item How quickly does information about attacks become publicly available?
\end{enumerate*}

\textbf{Contributions.} We make the following contributions.
\begin{itemize}
  \item \textbf{A Reusable Methodology for Incident Analysis.} We define a three step workflow of clustering, evidence extension, and feature analysis to support consistent measurements of attack lifecycle and impact. Our methodology and scripts can be reapplied as new attacks are reported. 
  \item \textbf{A Dataset with Linked Incident Evidence.} We present \incidentCount{} blockchain attack incidents from \xAccountCount{} \xlogo{} accounts and \incidentDatabaseCount{} public incident databases, unifying reports about the same attack while preserving source provenance and publication times.
  \item \textbf{Attack Lifecycle and Impact Analysis.} We analyze five research dimensions and derive lessons for vulnerability prevention, reporting, and cross-application detection.
\end{itemize}

\textbf{Findings.}
\begin{itemize}
	\item \textbf{Reported incidents are rising every year, and losses are heavy-tailed.}
	Annual counts rose from 24 in 2020 to \rqOnePeakCount{} in \rqOnePeakYear{}.
	The total reported losses exceeded \$\rqOneLossWholeBillions{} billion, with a median of \$\rqOneLossMedian{} (RQ1).
	Ethereum and BNB Smart Chain account for 80\% of the incidents, and DEX, lending and yield applications, account for over half of those with a known application type.
	
  \item \textbf{Attacks have shifted away from reentrancy and price oracle manipulation toward business logic and access control flaws.}
  Business logic (\rqTwoBusinessLogicPercent\%) and access control attacks (\rqTwoAccessControlPercent\%) lead overall.
  From \rqTwoFirstYear{} to \rqTwoLastYear{}, business logic increased from \rqTwoBusinessEarlyPercent\% to \rqTwoBusinessLastPercent\%, and access control increased from \rqTwoAccessEarlyPercent\% to \rqTwoAccessLastPercent\%.
  Over the same period, reentrancy attacks fell from \rqTwoReentrancyEarlyPercent\% to \rqTwoReentrancyLastPercent\% of incidents and price oracle manipulation attacks fell from \rqTwoOracleEarlyPercent\% to \rqTwoOracleLastPercent\%.
  Among the four most frequent categories in RQ2, price oracle manipulation still has the highest median loss, at \$\rqTwoLossOracleMedianK{},000.
  \item \textbf{Public-reporting delay varies by reported loss and vulnerability category.}
  The median interval from an attack to its earliest \xlogo{} report is \rqFiveMedianHours{} hours (RQ5).
  Across the five loss bands, the median delay falls from \rqFiveLowLossMedianHours{} hours for losses below \$10,000 to \rqFiveHighLossMedianHours{} hours for losses of at least \$10 million.
  Among the nine vulnerability categories compared, median delays range from \rqFiveInputMedianHours{} hours for input validation to \rqFiveAccessMedianHours{} hours for access control.
  \item \textbf{Attacks rely on shared infrastructure.}
  \rqFourCrossApplicationPercent\% of incidents involved several applications on one chain, frequently shared exchanges, lending pools, and oracles (RQ3).
  Tornado Cash is the most frequently used service among both funding sources and fund destinations (RQ4).
\end{itemize}

These findings point to five actionable lessons (Section~\ref{sec:discussion}).
First, vulnerability discovery should target application-specific business and authorization rules rather than generic code patterns.
Second, developers should prioritize controls by potential loss as well as frequency, since the third most frequently exploited  vulnerability, price oracle manipulation, causes the highest median loss.
Third, preventing initial losses requires intervention before execution, and later public reports can guide mitigation.
Fourth, detectors should monitor the state of every application an attack contacts, not only the victim's contracts.
Finally, recovery can start at the few shared services that repeatedly handle stolen funds.
\section{Definitions, Objectives, and Motivating Example}
\label{sec:background}

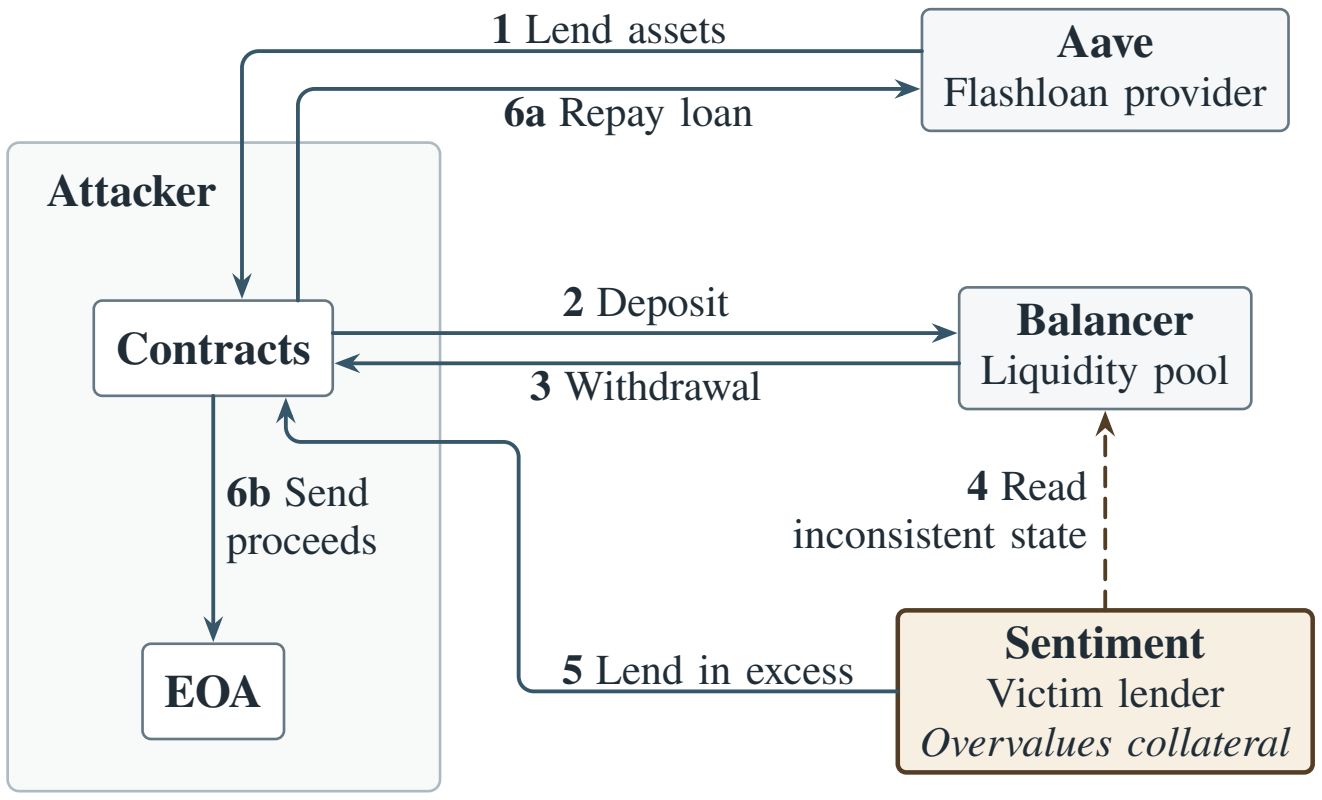
\begin{figure}[!t]
  \centering
\begingroup
\definecolor{roleink}{HTML}{202D36}%
\definecolor{rolerule}{HTML}{657783}%
\definecolor{rolefill}{HTML}{F5F7F8}%
\definecolor{flowink}{HTML}{365669}%
\definecolor{victimink}{HTML}{533D24}%
\definecolor{victimfill}{HTML}{F7EFE2}%
\definecolor{grouprule}{HTML}{AEBAC1}%
\newcommand{\rolehead}[1]{{\fontsize{8.7}{9.5}\selectfont\bfseries #1}}%
\newcommand{\steptext}[2]{\textbf{#1}\kern.3em#2}%
\begin{tikzpicture}[
  x=1mm,y=1mm,text=roleink,font=\normalfont\fontsize{8}{9.2}\selectfont,
  line cap=round,line join=round,outer sep=0pt,
  entity/.style={draw=rolerule,fill=rolefill,rounded corners=1.6pt,
    line width=.50pt,align=center,inner xsep=1.45mm,inner ysep=1.05mm,
    minimum height=6.3mm},
  victim/.style={entity,fill=victimfill,draw=victimink,line width=.85pt},
  asset/.style={draw=flowink,line width=.72pt,
    -{Stealth[length=1.7mm,width=1.28mm]},shorten >=.3pt},
  read/.style={asset,draw=victimink,dash pattern=on 1.25mm off .8mm},
  tag/.style={align=center,inner xsep=.5pt,inner ysep=1.40pt,
    font=\normalfont\fontsize{8}{9}\selectfont}
]
  \draw[rounded corners=2.2pt,draw=grouprule,fill=rolefill!65,
    line width=.50pt] (.4,.3) rectangle (29,43.2);
  \node[anchor=west,inner sep=0pt,font=\normalfont\fontsize{8.6}{9.5}\selectfont\bfseries]
    at (3,40) {Attacker};
  \node[entity,fill=white] (contracts) at (14,29.6) {\rolehead{Contracts}};
  \node[entity,fill=white] (eoa) at (14,6.9) {\rolehead{EOA}};
  \node[entity] (aave) at (73,48) {\rolehead{Aave}\\Flashloan provider};
  \node[entity] (pool) at (73,29.6) {\rolehead{Balancer}\\Liquidity pool};
  \node[victim] (victim) at (73,6.9) {\rolehead{Sentiment}\\Victim lender\\\emph{Overvalues collateral}};

  \draw[asset,rounded corners=1.1mm] ([yshift=1.25mm]aave.west) --
    node[tag,above,pos=.46]{\steptext{1}{Lend assets}} (15.9,49.25) --
    ([xshift=1.9mm]contracts.north);
  \draw[asset,rounded corners=1.1mm] ([xshift=5.6mm]contracts.north) --
    (19.6,46.75) -- node[tag,below,pos=.53]{\steptext{6a}{Repay loan}} ([yshift=-1.25mm]aave.west);
  \draw[asset] ([yshift=1.0mm]contracts.east) --
    node[tag,above]{\steptext{2}{Deposit}} ([yshift=1.0mm]pool.west);
  \draw[asset] ([yshift=-1.0mm]pool.west) --
    node[tag,below]{\steptext{3}{Withdrawal}} ([yshift=-1.0mm]contracts.east);
  \draw[read] (victim.north) --
    node[tag,left=1mm,align=right]{\steptext{4}{Read}\\inconsistent state} (pool.south);
  \draw[asset,rounded corners=1mm] (victim.west) --
    node[tag,above]{\steptext{5}{Lend in excess}} (34.2,6.9) --
    (34.2,23.4) -- (18.8,23.4) -- ([xshift=4.8mm]contracts.south);
  \draw[asset] (contracts.south) --
    node[tag,right=.7mm,align=left]{\steptext{6b}{Send}\\proceeds} (eoa.north);
\end{tikzpicture}%
\endgroup
  \caption{Roles and interactions in the Sentiment attack.}
  \label{fig:sentiment-attack}
\end{figure}

We introduce our study's concepts and analysis objectives through the April 2023 Sentiment attack in Fig.~\ref{fig:sentiment-attack}.

\subsection{Victim and Vulnerability}

Sentiment is a lending application on Arbitrum that lets users borrow against deposited collateral.
It values collateral representing a share of a Balancer pool using the pool's recorded asset balances and the supply of pool-share tokens.
During a withdrawal, Balancer can temporarily expose inconsistent values for these quantities.
Sentiment's valuation logic reads this intermediate state and can consequently overvalue the collateral, permitting borrowing beyond its actual value~\cite{sentimentPostmortem}.
This read-only reentrancy vulnerability enables the attack.

\begin{definition}[Victim and vulnerability]
An \emph{application} is a service implemented by one or more smart contracts.
A \emph{victim} is an application whose assets or security constraints an attack affects.
A \emph{vulnerability} is a flaw in application logic or its assumptions about interacting components that an attacker can exploit to violate a security constraint.
\end{definition}

Here, Sentiment is the victim, lending is its application type, and the failed constraint is that borrowing must remain within the limit supported by the collateral value.

\textbf{Objective 1: Identifying the victim application type and vulnerability.}
The Sentiment attack also involves Aave and Balancer, and public alerts often label an incident after a surface mechanism such as a flashloan~\cite{chainalysis2023euler} rather than the failed security constraint.
Identifying the victim application type and vulnerability requires separating the affected component and its violated constraint from the rest of the attack interactions.

\subsection{Attacker and Controlled Contracts}

The Sentiment attacker uses an externally owned account (EOA) to deploy an exploit contract.
That contract carries out the attack operations and creates a Sentiment account to hold collateral and borrow assets~\cite{sentimentPostmortem}.

\begin{definition}[Attacker, EOA, and attack contract]
An \emph{attacker} is the actor controlling the accounts and contracts used to execute an exploit.
An \emph{EOA} is an account whose holder can sign and initiate transactions using a private key.
An \emph{attack contract} is a smart contract used by the attacker to execute exploit operations.
Let $A_i$ denote the set of identified attacker-controlled addresses for incident $i$, each paired with its chain.
\end{definition}

One attacker can therefore act through several addresses with different execution roles.

\subsection{Exploit, Transactions, and Incident}
\label{sec:incident-definition}

The numbered steps in Fig.~\ref{fig:sentiment-attack} unfold within the Sentiment attack transaction~\cite{sentimentPostmortem}.
\textbf{(1)} The exploit contract temporarily borrows assets from Aave.
\textbf{(2)} The attacker deposits assets into Balancer, retaining a small pool-share position as collateral in the Sentiment account and a larger position outside it.
\textbf{(3)} The attacker withdraws the larger position and requests payment in native ETH.
Balancer burns the corresponding pool-share tokens and transfers ETH before updating its recorded asset balances.
The transfer invokes a callback in the exploit contract, returning execution control to the attacker during this inconsistent state.
\textbf{(4)} The attacker requests loans from Sentiment, whose valuation component reads the reduced token supply alongside the still-unadjusted balances and returns an inflated collateral value.
\textbf{(5)} Sentiment permits excess borrowing and withdrawals.
\textbf{(6a)} The attacker repays the loan and \textbf{(6b)} transfers the remaining proceeds to the EOA.

\begin{definition}[Exploit and attack transactions]
An \emph{exploit} is an execution process that uses a vulnerability to violate an application's security constraint.
An \emph{attack transaction} is a blockchain transaction that executes the exploit or a constituent step of it.
A transaction can contain multiple contract calls, and an exploit can span one or more transactions.
\end{definition}

Attack transactions capture only part of an attack.

\begin{definition}[Other attack-related transactions]
\emph{Other attack-related transactions} are transactions linked by evidence to the same attack episode that do not themselves execute the exploit or a constituent step.
Examples include transactions that fund an account, deploy a contract, or transfer proceeds after an attack.
For each episode $i$, let $T_i$ denote the identified attack transactions and let $U_i$ denote the other related transactions.
The two sets are disjoint, so $T_i\cap U_i=\varnothing$.
\end{definition}

For each exploit episode, we group attack transactions targeting the same vulnerability in the same victim, related transactions, and follow-up activity into an incident.

\begin{definition}[Incident]
\label{def:incident}
An \emph{incident} $i$ comprises one exploit episode together with its related preparation, fund movements, investigation, negotiation, and recovery.
Its identified transactions comprise $T_i\cup U_i$.
Independent exploit episodes against the same application remain separate incidents.
\end{definition}

\textbf{Objective 2: Extracting the attack interaction range.}
Within the Sentiment attack transaction, execution crosses Aave, Balancer, and Sentiment while also calling token contracts to transfer assets.
Across incidents, an attacker can act through multiple accounts in $A_i$, and an incident can include both attack transactions ($T_i$) and surrounding setup or transfer transactions ($U_i$).
To extract the attack interaction range, we need to treat $A_i$ as one actor and separate $T_i$ from $U_i$.

\subsection{Supporting Services, Assets, and Fund Flows}

Aave supplies temporary liquidity, Balancer holds pooled assets, and Sentiment's oracle computes the collateral value.
In step~(2), the attacker supplies WETH, WBTC, and USDC to Balancer and receives Balancer Pool Tokens (BPTs), some of which serve as collateral~\cite{sentimentPostmortem}.

\begin{definition}[Services, tokens, and liquidity]
A \emph{service provider} supplies functionality such as lending, exchange, pricing, routing, or bridging.
An \emph{oracle} supplies price or valuation information.
A \emph{token} is an asset represented and transferred through a smart contract.
A \emph{liquidity provider} supplies assets to a pool for operations such as swaps or loans.
\emph{Collateral} consists of assets pledged to support borrowing.
\end{definition}

The attacker temporarily acts as a liquidity provider to Balancer, while Aave provides the loan used to finance those deposits.
The borrowing in step~(1) and repayment in step~(6a) occur within the same transaction, as a flashloan requires.

\begin{definition}[Flashloan]
A \emph{flashloan} provides $q$ units of an asset without upfront collateral on condition that the borrower repays $q+f$ units, including a fee of $f$, within the same transaction.
The transaction reverts if repayment fails~\cite{qin2021flashloans}.
The lending application is the \emph{flashloan provider}.
A \emph{flash swap} similarly releases assets before checking the pool's repayment condition at the end of the transaction~\cite{uniswapFlashSwaps}.
We count evidence of either mechanism as \emph{observed flashloan support}.
\end{definition}

After repaying Aave, the Sentiment attacker sends the remaining proceeds to the EOA, an observed destination in this example.
Fund tracing can also show how the attacker obtained assets before execution, including assets for transaction fees.

\begin{definition}[Funding source and fund destination]
For incident $i$, a \emph{funding source} is an observed address or service in the attacker's pre-attack funding ancestry, including upstream funders.
A \emph{fund destination} is an address or service observed to receive attack proceeds, including an address that receives funds returned to the victim.
Let $S_i$ and $D_i$ denote these observed source and destination endpoints, respectively.
An endpoint can be an intermediate address along a traced flow.
\end{definition}

\emph{Reported victim loss} is the USD loss attributed to the affected application, using the accounting rules in RQ1.

\textbf{Objective 3: Distinguishing funding sources, flashloans, fund destinations, and victim loss.}
The Sentiment transaction combines Aave flashloan, Balancer deposits, excess borrowing from Sentiment, and proceeds sent to the attacker's EOA, while earlier funding covers transaction fees.
Conflating flashloan principal or intermediate pool transfers with stolen assets distorts both funding attribution and financial harm.
Analysis must therefore distinguish pre-attack funding sources ($S_i$), flashloan, post-attack fund destinations ($D_i$), and victim loss.

\subsection{Reports and Public-Reporting Delay}
\label{sec:public-reporting}

\begin{figure*}[!tbp]
  \centering
  \includegraphics[width=0.89\textwidth]{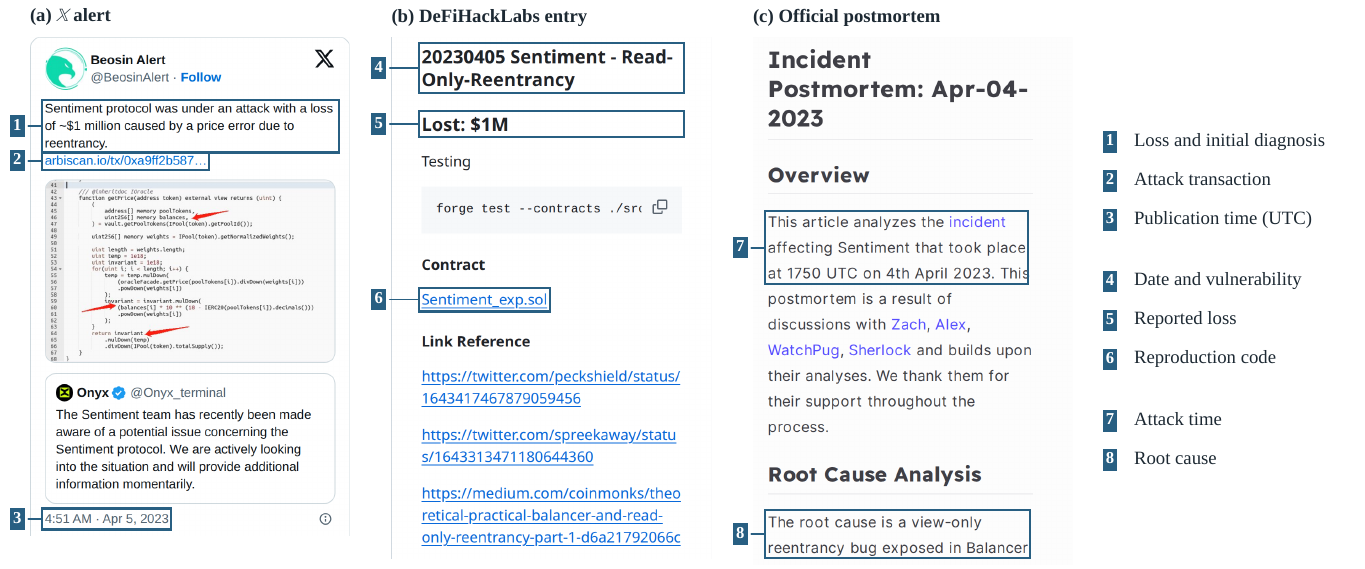}
  \caption{An \xlogo{} alert, a DeFiHackLabs entry, and the official postmortem for the Sentiment incident.}
  \label{fig:reporting-examples}
\end{figure*}

Three complementary public records document the Sentiment attack, as shown in Fig.~\ref{fig:reporting-examples}.
Beosin's \xlogo{} alert reports approximately \$1 million in losses and links to the attack transaction~\cite{sentimentBeosinAlert}.
DeFiHackLabs classifies the incident as read-only reentrancy and provides a loss estimate, reproduction code, and references~\cite{sentimentDatabase}.
Sentiment's official postmortem identifies the attacker account and contract and explains the pool-state inconsistency, excess borrowing, and repayment~\cite{sentimentPostmortem}.

\begin{definition}[Report]
A \emph{report} is a public record that describes an attack episode or a development within that episode.
An \emph{alert} communicates an initial finding, a \emph{database entry} catalogs incident attributes and references, and a \emph{postmortem} explains the attack mechanism and aftermath in detail.
Let $R_i$ denote the reports linked to incident $i$.
\end{definition}

\textbf{Objective 4: Selecting sources of blockchain attack incidents.}
Incident databases catalog attacks retrospectively, and security vendors publish alerts on \xlogo{}.
Among the sources we collected, \xOnlyCount{} incidents appeared only on \xlogo{} (Table~\ref{tab:collection}).
At the same time, general \xlogo{} feeds contain high-volume posts unrelated to specific exploits, and both databases and \xlogo{} accounts report out-of-scope events such as scams, rug pulls, and private-key compromises.
Assembling the dataset therefore requires selecting reliable incident databases and \xlogo{} accounts that regularly report specific attacks and screening records for in-scope blockchain application attacks.

\begin{definition}[Public-reporting delay]
\label{def:reporting-delay}
Let $t_0(i)$ be the selected attack timestamp and $X_i\subseteq R_i$ the set of archived \xlogo{} posts linked to incident $i$, with original publication timestamps $t_{\mathrm{pub}}(r)$.
Given the attack time and at least one archived \xlogo{} post, we define the publication time of the earliest \xlogo{} report and public-reporting delay for incident $i$ as follows:
\[
  t_p(i)=\min_{r\in X_i}t_{\mathrm{pub}}(r),\qquad
  \Delta_i=t_p(i)-t_0(i),
\]
with the difference expressed in hours.
\end{definition}

\textbf{Objective 5: Clustering reports into incidents and measuring public-reporting delay.}
Several sources can describe the same attack at different stages with inconsistent dates, quoted reposts, or references to earlier attacks.
Analysis must cluster reports whose victim, timing, chain, transaction or attacker identifiers, and explicit references support the same exploit episode while keeping independent episodes separate.
Measuring public-reporting delay then requires pairing the incident's attack timestamp $t_0(i)$ with the original publication time of its earliest \xlogo{} report $t_p(i)$.
\section{Data Collection}
\label{sec:data}

We first collected and cleaned incident records from both databases and \xlogo{} accounts, then clustered them into incidents.

\subsection{Collection Methodology}
\label{sec:methodology}

To address Objective~4, we collected records from selected \xlogo{} accounts and public incident databases.
We retrieved historical \xlogo{} posts between August 29 and September 4, 2026, and captured the five database snapshots on September 3, 2026.
The collected records give incident dates from \datasetStartYear{} to \datasetEndYear{}.
\xlogo{} provides timestamped alerts and follow-up evidence from investigators, while incident databases provide retrospectively curated entries with structured fields and references.
The sources can overlap in both incidents and publishers.
We therefore retained records separately and clustered them into incidents after cleaning.
Table~\ref{tab:collection} gives record counts before and after screening, the percentage of final incidents covered by each source, and the number exclusive to that source.

\begin{table}[!tbp]
\caption{Records and incident coverage by source.}
\label{tab:collection}
\centering
\small
\setlength{\tabcolsep}{4pt}
\begin{tabular}{@{}lrrrr@{}}
\toprule
Source & Collected & Selected & Coverage (\%) & Exclusive \\
\midrule
DeFiHackLabs & \defiHackLabsRecordCount{} & \defiHackLabsUniqueCount{} & \defiHackLabsCoveragePercent{} & \defiHackLabsExclusiveCount{} \\
DeFiLlama & \defiLlamaRecordCount{} & \defiLlamaUniqueCount{} & \defiLlamaCoveragePercent{} & \defiLlamaExclusiveCount{} \\
De.Fi & \defiFiRecordCount{} & \defiFiUniqueCount{} & \defiFiCoveragePercent{} & \defiFiExclusiveCount{} \\
BlockSec & \blockSecRecordCount{} & \blockSecUniqueCount{} & \blockSecCoveragePercent{} & \blockSecExclusiveCount{} \\
Rekt & \rektRecordCount{} & \rektUniqueCount{} & \rektCoveragePercent{} & \rektExclusiveCount{} \\
\xlogo{} (\xAccountCount{} accounts) & \xPostCount{} & \selectedXPostCount{} & \xCoveredPercent{} & \xOnlyCount{}$^{*}$ \\
\midrule
Total & \totalRecordCount{} & \selectedRecordCount{} & & \\
\bottomrule
\multicolumn{5}{@{}l@{}}{\footnotesize $^{*}$Incidents covered by no database.}
\end{tabular}
\end{table}

\textbf{\xlogo{} posts.} Informed by TxRay~\cite{wang2026txray}, we selected \xAccountCount{} \xlogo{} accounts
\footnote{We excluded four accounts in TxRay
that seldom reported specific attacks.}
that regularly published alerts or analyses of specific blockchain attacks.
Examples include \mbox{\textit{@PeckShieldAlert}}, \mbox{\textit{@CertiKAlert}}, and \mbox{\textit{@BlockSecTeam}}.
Together they yielded \xPostCount{} unique posts.
We preserved post IDs, authors, original publication times, URLs, quoted-post context, and attached images.

\textbf{Incident databases.} We collected records from five databases: DeFiHackLabs~\cite{sourceDefiHackLabs}, DeFiLlama~\cite{sourceDefiLlama}, De.Fi~\cite{sourceDeFi}, Rekt~\cite{sourceRekt}, and BlockSec~\cite{sourceBlockSec}.
We selected these databases because prior studies used them to collect blockchain attack incidents~\cite{zhou2023defi,carpentier2025crime,wang2025tracellm,su2026tracexp,wang2026txray}.
Each database contributed incidents absent from the other four.
These databases provide victim names, dates, reported losses, and attack classifications.
Some databases also provide affected chains, summaries, transaction hashes, and proof-of-concept code.

\textbf{Scope.} We focus on attacks that exploit vulnerabilities in victim blockchain applications.
We excluded honeypots, rug pulls, private-key compromises, social engineering, insolvencies, and exit scams.
We also excluded compromises of infrastructure, supply chains, firmware, off-chain signing systems, validators, or third-party dependencies.
Incidents confined to purely centralized financial services, including centralized exchanges, were also outside the study scope.

\textbf{Clustering.} To address Objective~5, we linked records according to Definition~\ref{def:incident}.
We extracted victim names, incident dates and chains, transaction hashes, attacker addresses, and explicit report references, then searched the complete record corpus for matches.
We merged reports when the identifiers and references pointed to the same exploit episode and kept distinct episodes separate.
We then assessed incident eligibility using the clustered evidence.
Section~\ref{sec:distribution} summarizes clustering outcomes and reports record and incident exclusions.

\textbf{Extension.} When the collected reports left gaps for objectives, we searched the web using the victim name, incident date, and available transaction or address identifiers.
We followed relevant reports to identify attack transaction hashes and attacker-controlled EOAs and contracts, checking that each identifier referred to the same incident.
For supported chains, we retrieved available contract source code through Sourcify and Etherscan, and transaction call traces, receipts, and bytecode through QuickNode and explorer interfaces.
For analysis, we linked these reports and artifacts to the incident.

\textbf{Extracting evidence.} We used scripts to extract evidence from source records, additional reports, and blockchain artifacts for both direct measurement and expert analysis.
For RQ5, the script calculated public-reporting delay by subtracting the selected attack timestamp from the original publication time of the earliest \xlogo{} report linked to the incident.
For RQ2, the scripts identified features in attack transaction traces, such as a callback into an active contract or a write to a price oracle.
During expert review, the analysts used these features alongside incident reports and available contract code to identify the failed application constraint and assign a vulnerability category.
For RQ3 and RQ4, we linked application contacts, funding sources, and destinations to the transactions, addresses, or execution steps that supported each assignment.
We marked features with insufficient evidence as unknown and used supported features in the other analyses.
The same workflow supports dataset updates as new incidents emerge.

\textbf{Independent review and reconciliation.} Two of the authors independently applied the definitions and objectives in Section~\ref{sec:background} to the extracted evidence.
When they disagreed about whether the evidence supported an assignment, they revisited the linked reports, contract code, or transaction traces and recorded the field as unknown if the evidence remained insufficient.
We measured agreement using Cohen's $\kappa$~\cite{cohen1960agreement} separately for vulnerability category (RQ2), attack interaction range (RQ3), and funding sources and destinations (RQ4).
For RQ1 and RQ5, scripts computed incident and loss distributions and public-reporting delays from recorded attributes and timestamps, without independent ratings.
\subsection{Methodological Results}
\label{sec:distribution}

\begin{table}[!tbp]
\caption{Excluded source records.}
\label{tab:screening}
\centering
\small
\setlength{\tabcolsep}{4pt}
\begin{tabular*}{\columnwidth}{@{}l@{\extracolsep{\fill}}rr@{}}
\toprule
Reason & \xlogo{} & Databases \\
\midrule
\multicolumn{3}{@{}l}{\textit{Record suitability}} \\
\addlinespace[2pt]
No concrete incident & \screeningRejectNonIncidentXCount{} & \screeningRejectNonIncidentDatabaseCount{} \\
Not blockchain-related & \screeningRejectNonBlockchainXCount{} & \screeningRejectNonBlockchainDatabaseCount{} \\
Periodic roundup & \screeningRejectRoundupXCount{} & \screeningRejectRoundupDatabaseCount{} \\
Multiple distinct incidents & \screeningRejectMultiIncidentXCount{} & \screeningRejectMultiIncidentDatabaseCount{} \\
Uncertain incident evidence & \screeningUncertainXCount{} & \screeningUncertainDatabaseCount{} \\
Invalid evidence reference & \screeningInvalidEvidenceReferenceXCount{} & \screeningInvalidEvidenceReferenceDatabaseCount{} \\
Unresolved incident identity & \screeningUnresolvedIdentityXCount{} & \screeningUnresolvedIdentityDatabaseCount{} \\
\addlinespace[5pt]
\multicolumn{3}{@{}l}{\textit{Scope}} \\
\addlinespace[2pt]
Scams, exits, or insider actions & \screeningUnifiedFraudXCount{} & \screeningUnifiedFraudDatabaseCount{} \\
Key or credential compromise & \screeningUnifiedCredentialsXCount{} & \screeningUnifiedCredentialsDatabaseCount{} \\
Social engineering & \screeningUnifiedSocialXCount{} & \screeningUnifiedSocialDatabaseCount{} \\
Infrastructure or services & \screeningUnifiedInfrastructureXCount{} & \screeningUnifiedInfrastructureDatabaseCount{} \\
Chain or execution layer & \screeningUnifiedChainXCount{} & \screeningUnifiedChainDatabaseCount{} \\
Non-attack activity or losses & \screeningUnifiedNonattackXCount{} & \screeningUnifiedNonattackDatabaseCount{} \\
Uncertain scope or identity & \screeningUnifiedUncertainXCount{} & \screeningUnifiedUncertainDatabaseCount{} \\
\midrule
Total & \screeningAllExcludedXCount{} & \screeningAllExcludedDatabaseCount{} \\
\bottomrule
\end{tabular*}
\end{table}

\textbf{Record exclusions.} Of the \totalRecordCount{} collected records, \screeningAllExcludedRecordCount{} were excluded during record screening and scope review, leaving \screeningFinalRecordCount{} records supporting \incidentCount{} incidents.
Table~\ref{tab:screening} groups all excluded records by reason and source family.
For each excluded incident, we counted its records under its primary exclusion reason.
Scams and exit events dominated database scope exclusions, while social engineering was the most frequent primary reason among \xlogo{} records excluded for scope reasons.
Initial record screening excluded \screeningExcludedRecordCount{} records and retained \selectedRecordCount{} for clustering.
Of these, \screeningAssignedRecordCount{} were assigned to \screeningCandidateCount{} candidate incidents.
Among the unassigned records, \screeningUnresolvedRecordCount{} had unresolved incident identities and \screeningMultiEventRecordCount{} described multiple events without a single incident assignment.
Clustering consolidates reports about the same episode while preserving their supporting evidence.
Review of the clustered evidence excluded a further \screeningMemberExclusionCount{} member records, leaving \screeningFinalRecordCount{} records in the final \incidentCount{} incidents.
The uncertain scope or identity group combines uncertain or disputed scope and insufficient incident identification.
We excluded the StoicDAO incident because the sources disagreed on its classification.
De.Fi reported an exploit~\cite{defi2023stoicdao}, and SlowMist listed it as a rug pull~\cite{slowmist2023stoicdao}.

\textbf{Source coverage.} Database records cover \databaseCoveredCount{} incidents (\databaseCoveredPercent\%) and \xlogo{} posts cover \xCoveredCount{} (\xCoveredPercent\%), with \bothSourceFamiliesCount{} incidents appearing in both families.
\xlogo{} posts alone contribute \xOnlyCount{} incidents (Table~\ref{tab:collection}).
At the individual-source level, \exactlyOneSourceCount{} incidents (\exactlyOneSourcePercent\%) appear in exactly one source, while \atLeastFiveSourceCount{} (\atLeastFiveSourcePercent\%) appear in at least five.
DeFiHackLabs has the widest individual coverage (\defiHackLabsCoveragePercent\%), DefimonAlerts leads the \xlogo{} accounts (\defimonAlertsCoveragePercent\%), and \sourcesWithExclusiveIncidentCount{} of the \sourceCount{} sources contribute exclusive incidents.
Therefore, combining sources broadens incident coverage and linking records avoid duplication.

\textbf{Agreement and disagreement.}
Table~\ref{tab:expert-agreement} reports Cohen's $\kappa$ for the two authors' initial assignments, adjusting for the agreement expected by chance given how often each author used each label.
For vulnerability category and attack interaction range, the authors agree when they assign the same category to an incident.
For funding sources and destinations, agreement requires both authors to identify the same set of sources and the same set of destinations.
Matching unknown assignments count as agreement.
All three $\kappa$ values exceed 0.92, indicating that the authors agreed closely across all three fields even after accounting for chance.

\begin{table}[!tbp]
\caption{Inter-rater agreement before reconciliation.}
\label{tab:expert-agreement}
\centering
\small
\setlength{\tabcolsep}{3pt}
\begin{tabular}{@{}lrrrrr@{}}
\toprule
& \multicolumn{2}{c}{Incidents} & \multicolumn{2}{c}{Agreement rate} & \\
\cmidrule(lr){2-3}\cmidrule(lr){4-5}
RQ & Exact match & Disagree & Observed & Expected & Cohen's $\kappa$ \\
\midrule
RQ2 & 1,934 & 116 & 94.34\% & 22.47\% & \textbf{0.9270} \\
RQ3 & 1,982 & 68 & 96.68\% & 37.70\% & \textbf{0.9468} \\
RQ4 & 1,979 & 71 & 96.54\% & 7.70\% & \textbf{0.9625} \\
\bottomrule
\end{tabular}
\end{table}

For example, in the Equilibria Finance incident, one author assigned \textbf{business logic} because the protocol allowed users to transfer staking shares that should have been non-transferable~\cite{equilibria2025security}, which is against the protocol's intended business logic.
The other author assigned \textbf{asset accounting} because the reward payout is calculated from each holder's current share (asset) balance~\cite{tenarmor2025equilibria}.
After discussion, we found that the root cause was a failure of accounting for the staking share, and hence, we agreed on \textbf{asset accounting} as the vulnerability.
All disagreements were resolved via this process.
\section{Results}
\label{sec:results}

We organize the analysis and findings by RQ1--RQ5.
\begingroup
\renewcommand{\resultslot}[2]{\par\smallskip\noindent
  \fbox{\begin{minipage}{\dimexpr\columnwidth-2\fboxsep-2\fboxrule\relax} \small\textbf{RQ#1 result.} #2
  \end{minipage}}\par\smallskip}
\rqheading{1}{Incident and Loss Distributions}
\begin{figure}[!tbp]
  \centering
  \includegraphics[width=0.8\columnwidth]{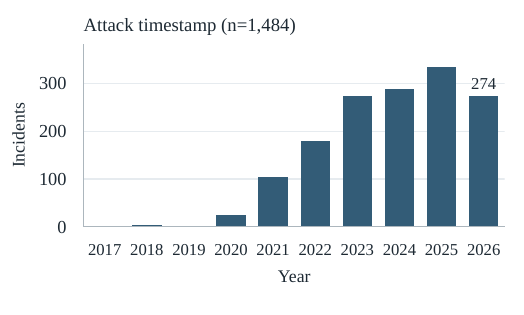}
  \caption{Annual incident counts through September 4, 2026.}
  \label{fig:rq1-incident-years}
\end{figure}
\begin{figure*}[!tbp]
  \centering
  \includegraphics[width=\textwidth]{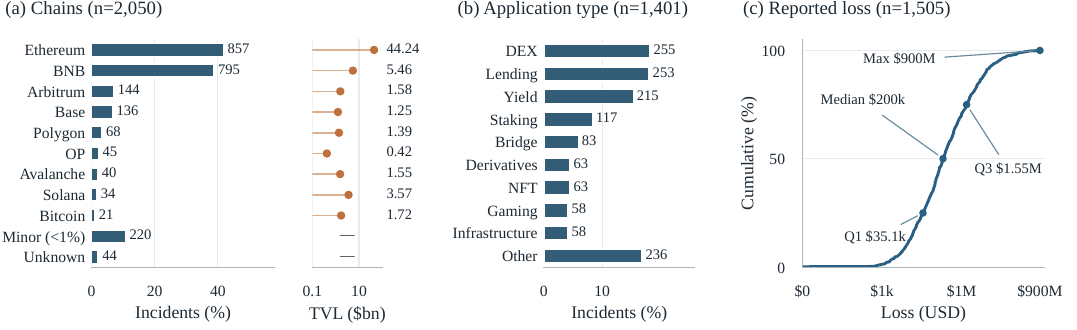}
  \caption{Incidents by (a) chain (mean TVL on a log scale), (b) victim application type, and (c) reported USD loss.}
  \label{fig:rq1-incident-distributions}
\end{figure*}

RQ1 examines incident and loss distributions across time, blockchains, and victim application types.
\textbf{Analysis.} Building on the \incidentCount{} incidents assembled under Objectives~4 and~5, RQ1 addresses the victim application-type part of Objective~1 and the victim-loss part of Objective~3.
We counted each of the \incidentCount{} incidents once per identified chain and retained a separate category for incidents with no identified chain.
As a proxy for DeFi economic activity, we used mean daily total value locked (TVL) in USD from January 1, 2020, through September 4, 2026~\cite{defillamaChainTvl}.
We classified victim applications by function using an adaptation of DeFiLlama's protocol categories~\cite{defillamaProtocolCategories}.
For applications with several functions, the category follows the affected component.
We used victim-contract source code, incident reports, or project documentation to identify the application type.
We excluded 649 incidents from the application-type distribution because none of these sources established a victim application type.
The application-type distribution covers the remaining \rqOneAppPieCount{} incidents.
Annual counts use the \rqOneDatedIncidentCount{} incidents with an attack timestamp.
For each of the \rqOneLossCount{} incidents with an eligible loss, we used its USD value for gross loss.
The loss distribution includes \rqOneZeroLossCount{} zero values.
We fitted lognormal, Weibull, and log-logistic models to the \rqOnePositiveLossCount{} positive losses by maximum likelihood.
We compared the models using the Akaike information criterion (AIC)~\cite{akaike1974identification}.

\textbf{Results.} \textit{Incidents over time.} The annual count of observed incidents rose every year from 2020 through \rqOnePeakYear{}, increasing from 24 to \rqOnePeakCount{} (Fig.~\ref{fig:rq1-incident-years}).
The 2026 bar contains \rqOneCurrentYearObserved{} observed incidents through September 4.

\textit{Incidents by chain.} Ethereum (857 incidents, 41.8\%) and BNB Smart Chain (795, 38.8\%) have the most incidents in Fig.~\ref{fig:rq1-incident-distributions}(a).
They also have the highest mean TVL among the chains compared, at \$44.24 billion and \$5.46 billion, respectively.
Solana has a mean TVL of \$3.57 billion and appears in 34 incidents overall.
Chains with less than 1\% of incidents each collectively appear in 220 incidents (10.7\%).

We also compared incident counts with the mean number of daily active sending addresses on six Ethereum Virtual Machine (EVM) chains over the \rqOneActivityDays{} dates in 2025 with data for all six~\cite{defillamaChainActiveAddresses}.
BNB Smart Chain ranks first on both measures (\rqOneActivityBnbAddresses{} million daily active sending addresses and \rqOneActivityBnbCount{} incidents).
Ethereum ranks second by incident count (\rqOneActivityEthereumCount{}), although both Base and Polygon have more daily active sending addresses than Ethereum's \rqOneActivityEthereumAddresses{} million.
Therefore, sending activity and incident counts rank chains differently.

\textit{Incidents by victim application type.} Fig.~\ref{fig:rq1-incident-distributions}(b) shows that decentralized exchanges (DEX, 255 incidents, 18.2\%), Lending (253, 18.1\%), and Yield (215, 15.3\%) together account for more than half of the incidents in the application-type distribution.
The concentration in these three functions highlights applications that manage liquid assets and financial positions as the most frequent victims.

\textit{Reported loss.} Fig.~\ref{fig:rq1-incident-distributions}(c) shows a strongly right-skewed loss distribution.
The median is \$\rqOneLossMedian{}, and the interquartile range is \$\rqOneLossFirstQuartile{}--\$\rqOneLossThirdQuartile{}.
DeFiHackLabs reports a loss of \$\rqOneLossMaxMillion{} million for BeautyChain~\cite{defihacklabsBeautyChain}, the largest loss estimate in our dataset.
On April 22, 2018, an integer overflow in BeautyChain's batch transfer function allowed the attacker to create BEC tokens~\cite{beautyChainTransaction}.
Across the \rqOneLossCount{} incidents with eligible loss amounts, reported gross losses totaled \$\rqOneLossTotalUSD{}.
The lognormal has the lowest AIC, followed by the log-logistic ($\Delta\mathrm{AIC}=\rqOneLoglogisticDeltaAic{}$) and Weibull ($\Delta\mathrm{AIC}=\rqOneWeibullDeltaAic{}$).
Quantile deviations and the bootstrap Kolmogorov--Smirnov (KS) result ($D=\rqOneLognormalKs{}$, $p=\rqOneLognormalBootstrapP{}$) indicate deviations from lognormality.

\resultslot{1}{Incident counts increase  each year from 2020 through \rqOnePeakYear{}.
Ethereum and BNB Smart Chain have the most incidents overall, while chain activity and incident count differ.
DEX, Lending, and Yield account for over half of application-type observations.
Reported losses have a long right tail, with a median loss of \$\rqOneLossMedian{} and a maximum loss of \$\rqOneLossMaxMillion{} million.}
\rqheading{2}{Victim Vulnerabilities over Time}
\begin{table*}[!tbp]
\caption{Vulnerability categories and incident counts (n=\rqTwoPrimaryCount{}).}
\label{tab:vulnerability-categorization}
\centering
\footnotesize
\begin{tabularx}{\textwidth}{@{}p{0.05\textwidth}>{\raggedright\arraybackslash}p{0.2\textwidth}>{\raggedright\arraybackslash}Xr@{}}
\toprule
Code & Category & Definition & Count (\%) \\
\midrule
RC01 & Access control & Missing or incorrect identity, role or ownership checks allow a principal to perform an operation or access a resource without the required authorization. & 238 (20.0) \\
\addlinespace[2pt]
RC02 & Message and proof verification & The application accepts a message, signature, event or proof without correctly verifying its authenticity, integrity, domain, validity or uniqueness, enabling forgery or replay. & 52 (4.4) \\
\addlinespace[2pt]
RC03 & Input validation & The application accepts caller-controlled values or referenced objects without enforcing the required bounds, identities, types or relationships for the operation. & 142 (11.9) \\
\addlinespace[2pt]
RC04 & Initialization and upgrade & Initialization, migration, upgrades or associated storage handling fail to preserve the intended code, ownership, state configuration or storage interpretation. & 49 (4.1) \\
\addlinespace[2pt]
RC05 & Reentrancy & An external callback or nested invocation observes or modifies inconsistent intermediate state before an enclosing operation has restored its required invariants. & 76 (6.4) \\
\addlinespace[2pt]
RC06 & Arithmetic and precision & Errors in numeric representation or calculation, including overflow, truncation, rounding, scaling or unit conversion, produce exploitable deviations from the intended calculation. & 74 (6.2) \\
\addlinespace[2pt]
RC07 & Asset accounting & Incorrect accounting updates cause recorded balances, debts, shares, supply or claims to diverge from the assets or obligations they represent. & 93 (7.8) \\
\addlinespace[2pt]
RC08 & Price oracle manipulation & An attacker manipulates a price oracle's input or reported price, and the application relies on the distorted signal to make an exploitable valuation or transaction decision. & 172 (14.4) \\
\addlinespace[2pt]
RC09 & Business logic & An application permits an unsafe operation or state transition because a specific business rule or economic constraint is missing, incorrect or inadequately enforced. & 250 (21.0) \\
\addlinespace[2pt]
RC10 & External dependency & The application relies on behavior that an external contract, token or protocol does not guarantee, or incorrectly handles an external call's success, failure or effects. & 16 (1.3) \\
\addlinespace[2pt]
RC11 & Governance design & Defects in voting power, snapshots, quorum, proposal constraints or execution rules allow an adversary to obtain or execute decisions that violate intended governance safeguards. & 11 (0.9) \\
\addlinespace[2pt]
RC12 & Transaction ordering and timing & Application correctness depends on unsafe assumptions about transaction order, deadlines, state freshness, settlement or finality that an adversary can violate. & 7 (0.6) \\
\addlinespace[2pt]
RC13 & Weak randomness & Weaknesses in randomness generation or use allow an adversary to predict, bias or selectively accept an outcome intended to be unpredictable and resistant to manipulation. & 12 (1.0) \\
\addlinespace[2pt]
RC14 & Resource and failure handling & Unbounded work, inadequate resource limits or uncontrolled failure propagation allow an adversary to prevent the application from completing required operations. & 0 (0.0) \\
\addlinespace[2pt]
\bottomrule
\end{tabularx}
\end{table*}

RQ2 examines which victim vulnerabilities recur, how their composition changes over time, and how reported losses vary across the most frequent categories.
We synthesized \rqTwoCategoryCount{} categories from empirical attack studies~\cite{zhou2023defi,chaliasos2024tools}, OWASP's smart-contract security guidance~\cite{owasp2026sctop10}, and the Smart Contract Weakness Classification Registry~\cite{swcRegistry}.
Table~\ref{tab:vulnerability-categorization} defines these categories.
\textbf{Analysis.} To address Objective~1, we used attack transactions, smart contract source code, or detailed reports to identify the exploitation mechanism and assign one vulnerability category per classified incident.
When several categories fit an incident, we selected only the category that described its root-cause vulnerability.
We computed category shares from \rqTwoPrimaryCount{} incidents and excluded \rqTwoNoPrimaryCount{} because the available evidence did not support an assignment.
Of the classified incidents, \rqTwoMissingTimeCount{} lacked an attack timestamp and five incidents occurred before \rqTwoFirstYear{}.
We computed annual shares by incident date across \rqTwoTemporalCount{} classified incidents.

\textbf{Results.} \textit{Vulnerability composition.} We find that business logic (RC09; \rqTwoBusinessLogicCount{}, \rqTwoBusinessLogicPercent\%) and access control (RC01; \rqTwoAccessControlCount{}, \rqTwoAccessControlPercent\%) are the two largest categories, followed by price oracle manipulation (RC08; \rqTwoOracleCount{}, \rqTwoOraclePercent\%) and input validation (RC03; \rqTwoInputCount{}, \rqTwoInputPercent\%).
The SWC Registry describes flaws in resource and failure handling (RC14)~\cite{swcRegistry}, but we found no public reports in our dataset documenting their exploitation.
Business logic and access control lead overall, pointing to common safeguard failures alongside defects in numerical operations and the handling of interactions.

\begin{figure*}[t]
  \centering
  \captionsetup{skip=4pt}
  \captionsetup[subfigure]{skip=3pt}
  \subcaptionbox{Annual shares to Sept.~2026 ($n=\text{\rqTwoTemporalCount{}}$).\label{fig:rq2-vulnerabilities}}{%
    \includegraphics{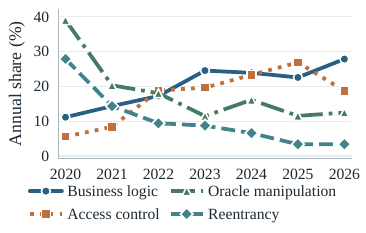}}\hfill
  \subcaptionbox{Median loss and quartiles ($n=\rqTwoLossEligibleCount{}$).\label{fig:rq2-vulnerability-loss}}{%
    \includegraphics{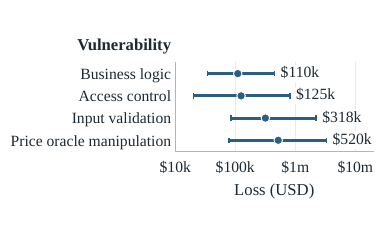}}\hfill
  \subcaptionbox{Top ten applications ($n=\rqFourCrossApplicationCount{}$).\label{fig:application-contacts}}{%
    \includegraphics{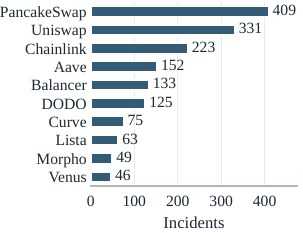}}
  \caption{Vulnerability trends, losses for the four most frequent categories, and contacts in cross-application incidents.}
  \label{fig:vulnerabilities-and-contacts}
\end{figure*}
\textit{Vulnerabilities over time.} Fig.~\ref{fig:rq2-vulnerabilities} shows annual shares for business logic, access control, price oracle manipulation, and reentrancy.
We omit incidents before 2020 from the analysis as it has very few reported incidents.
Business logic (RC09) rises from \rqTwoBusinessEarlyPercent\% in \rqTwoFirstYear{} to \rqTwoBusinessLastPercent\% in \rqTwoLastYear{}, despite fluctuations in 2024 and 2025.
Access control (RC01) rises from \rqTwoAccessEarlyPercent\% in \rqTwoFirstYear{} to a peak of \rqTwoAccessPeakPercent\% in 2025, then falls to \rqTwoAccessLastPercent\% in \rqTwoLastYear{}.
Price oracle manipulation (RC08) declines overall from \rqTwoOracleEarlyPercent\% in \rqTwoFirstYear{} to \rqTwoOracleLastPercent\% in \rqTwoLastYear{}, despite a rebound in 2024.
Reentrancy (RC05) falls from \rqTwoReentrancyEarlyPercent\% to \rqTwoReentrancyLastPercent\% over the same period.
\emph{Thus, annual vulnerability shares shift toward business logic and access control, while reentrancy and price oracle manipulation account for smaller shares over time.}

\textit{Vulnerabilities and loss.} Fig.~\ref{fig:rq2-vulnerability-loss} compares reported losses for the four most frequent vulnerability categories.
We joined these assignments to the losses, retaining \rqTwoLossEligibleCount{} of \rqTwoLossSelectedCount{} incidents.
Dots mark medians, and bars span the interquartile range for each category.
Price oracle manipulation has the highest median loss (\$\rqTwoLossOracleMedianK{}k), followed by input validation (\$\rqTwoLossInputMedianK{}k), access control (\$\rqTwoLossAccessMedianK{}k), and business logic (\$\rqTwoLossBusinessMedianK{}k).

\resultslot{2}{Business logic and access control have the largest overall shares of occurrence, followed by price oracle manipulation.
The annual shares of business logic and access control have risen overall, while those of price oracle manipulation and reentrancy have declined.
Price oracle manipulation has the highest median reported loss among the four most frequent vulnerability categories, followed by input validation.}
\rqheading{3}{Attack Interaction Range}

RQ3 characterizes the non-asset applications contacted during attack transactions using \rqFourCategoryCount{} categories: single application, cross application, and cross chain.
\textbf{Analysis.} To address Objective~2, we treated attacker-controlled addresses ($A_i$) as one actor and grouped external contacts observed in attack transactions ($T_i$) by application and chain.
We excluded token contracts when determining application scope because they are often the lost assets themselves.
This keeps application scope focused on interactions with services.
An application can contain any number of contracts.
Single application denotes one application on one chain, with complete transaction coverage and application identification.
Cross application denotes at least two named applications on one chain.
Cross chain takes precedence when non-asset applications are observed on at least two chains.
Scope shares use the \rqFourRangeClassifiedCount{} incidents with known application scope.
We excluded the remaining 801 incidents.
Evidence was insufficient to classify \rqFourUnknownCount{} incidents, and the classification did not apply to \rqFourInapplicableCount{} incidents.

\textbf{Results.} \textit{Application scope.} Cross application is the largest category, with \rqFourCrossApplicationCount{} incidents (\rqFourCrossApplicationPercent\%), followed by \rqFourSingleApplicationCount{} single-application incidents (\rqFourSingleApplicationPercent\%) and \rqFourCrossChainCount{} cross-chain incidents (\rqFourCrossChainPercent\%).
The predominance of cross-application incidents shows that attacks commonly traverse several services within the same chain.

\textit{Application contacts.} Fig.~\ref{fig:application-contacts} ranks applications by the number of cross-application incidents in which they were contacted.
We counted each application once per incident across the \rqFourCrossApplicationCount{} incidents in this category.
PancakeSwap and Uniswap are the most frequently contacted applications.
The top ten span decentralized exchanges (PancakeSwap, Uniswap, Balancer, DODO, and Curve), lending services (Aave, Lista, Morpho, and Venus), and oracle service (Chainlink).
The prominence of these services shows that attack transactions repeatedly contact liquidity, lending, and price infrastructure.

\resultslot{3}{Cross-application contact accounts for \rqFourCrossApplicationPercent\% of incidents with an application-scope category.
Frequently contacted services span exchanges, lending, and oracles.}
\rqheading{4}{Attack Funding, Losses, and Destinations}
\begin{figure}[!tbp]
  \centering
  \includegraphics[width=\columnwidth]{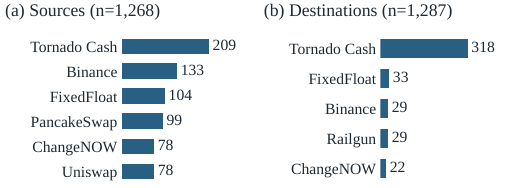}
  \caption{Top services for (a) funding and (b) destinations.}
  \label{fig:rq3-funding-and-destinations}
\end{figure}

RQ4 examines the observed sources and destinations of attack-related funds and compares reported victim losses between incidents with and without flashloan support.
\textbf{Analysis.} To address Objective~3, we summarized funding sources ($S_i$) and fund destinations ($D_i$) separately across the \rqThreeIncidentCount{} incidents.
We extracted call traces for evidence of flashloan support.
We joined the resulting incident groups to RQ1's USD loss estimates, retaining true zeros and excluding unavailable loss values.
The source and destination rankings use the \rqThreeSourceObservedCount{} and \rqThreeDestinationObservedCount{} incidents with retained funding and destination endpoints, respectively.
Unresolved addresses occur in \rqThreeSourceUnresolvedCount{} incidents with funding sources and \rqThreeDestinationUnresolvedCount{} incidents with fund destinations, including cases that have named endpoints.

\textbf{Results.} \textit{Funding sources and destinations.} Fig.~\ref{fig:rq3-funding-and-destinations} ranks top five services by incident count.
We can observe that
Tornado Cash leads with \rqThreeSourceTornadoCashCount{} incidents, followed by Binance (\rqThreeSourceBinanceCount{}) and FixedFloat (\rqThreeSourceFixedFloatCount{}).
Tornado Cash also leads among destinations (\rqThreeDestinationTornadoCashCount{} incidents), followed by FixedFloat (\rqThreeDestinationFixedFloatCount{}), with Binance and Railgun tied for third (\rqThreeDestinationBinanceCount{} each).
The funding sources span several recurring services, while the destinations are more concentrated in Tornado Cash.

\textit{Loss and flashloan.} We found evidence of flashloan support in \rqThreeFlashObservedCount{} incidents (\rqThreeFlashObservedPercent\%).
The remaining \rqThreeFlashNotObservedCount{} incidents had unknown flashloan support.
The loss comparison uses the \rqThreeFlashObservedLossCount{} and \rqThreeFlashNotObservedLossCount{} incidents with eligible loss estimates in the two groups, respectively.
Incidents with flashloan support have a median reported loss of \$\rqThreeFlashObservedLossMedianUsd{} and an interquartile range of \$\rqThreeFlashObservedLossQOneUsd{}--\$\rqThreeFlashObservedLossQThreeUsd{}.
For incidents without observed flashloan support, the median loss is \$\rqThreeFlashNotObservedLossMedianUsd{} and the interquartile range is \$\rqThreeFlashNotObservedLossQOneUsd{} to \$\rqThreeFlashNotObservedLossQThreeUsd{}.

\resultslot{4}{Tornado Cash is the most frequently used service among both funding sources and destinations.
Incidents with evidence of flashloan support have lower median reported victim loss.}
\rqheading{5}{Public-Reporting Delay}
\begin{figure*}[!tbp]
  \centering
  \begin{subfigure}[b]{0.28\textwidth}
    \includegraphics[width=\linewidth]{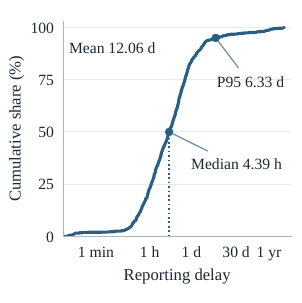}
    \caption{All timed incidents ($n=\rqFivePairCount{}$).}
    \label{fig:rq5-delay-overall}
  \end{subfigure}\hfill
  \begin{subfigure}[b]{0.30\textwidth}
    \includegraphics[width=\linewidth]{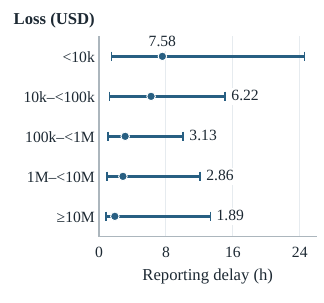}
    \caption{By reported loss ($n=\rqFiveLossPairCount{}$).}
    \label{fig:rq5-delay-loss}
  \end{subfigure}\hfill
  \begin{subfigure}[b]{0.40\textwidth}
    \includegraphics[width=\linewidth]{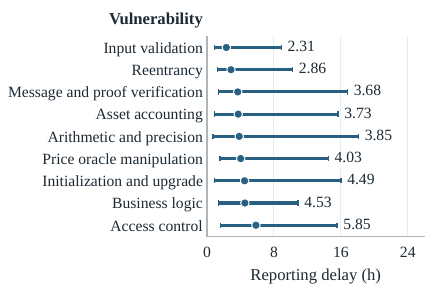}
    \caption{By vulnerability category ($n=\rqFiveDisplayedPairCount{}$).}
    \label{fig:rq5-delay-vulnerability}
  \end{subfigure}
  \caption{Delay to the earliest \xlogo{} report.
  In (b) and (c), labeled dots mark medians and bars span interquartile ranges.}
  \label{fig:rq5-delay-distribution}
\end{figure*}

Public-reporting delay indicates how quickly incident information becomes available to users and other stakeholders to guide response and mitigation.
\textbf{Analysis.} To address Objective~5, we computed $\Delta_i$ using the attack and publication timestamps in Definition~\ref{def:reporting-delay}.
We used the original publication times of \xlogo{} posts and excluded nested quoted posts.
Of the \rqFiveCandidatePairCount{} incidents with both timestamps, we excluded \rqFiveExcludedNegativeCount{} negative intervals in which the \xlogo{} posts are pre-attack mitigation notices that preceded the attack time.
This leaves \rqFivePairCount{} incidents.
For the \rqFiveLossPairCount{} incidents with a reported USD loss (RQ1), we compared median delays across five loss bands and computed Spearman's rank correlation between loss and delay.
We also compared median delays across the nine RQ2 vulnerability categories with at least 20 timed incidents each.
We excluded the other five categories with fewer than 20 timed incidents.

\textbf{Results.} \textit{Delay distribution.} Fig.~\ref{fig:rq5-delay-distribution}(\subref{fig:rq5-delay-overall}) shows the cumulative reporting delays.
The median delay to the earliest \xlogo{} report is \rqFiveMedianHours{} hours, with an interquartile range of \rqFiveFirstQuartileHours{}--\rqFiveThirdQuartileHours{} hours.
The mean delay is \rqFiveMeanDays{} days, with a sample standard deviation of \rqFiveSampleSdDays{} days.
The earliest \xlogo{} report appeared within one hour of the attack in \rqFiveWithinHourPercent\% of these incidents, and within 24 hours in \rqFiveWithinDayPercent\% of the incidents.
A few long delays significantly increase the mean and standard deviation.

\textit{Reported loss and delay.} Median reporting delay decreases across the five loss bands in Fig.~\ref{fig:rq5-delay-distribution}(\subref{fig:rq5-delay-loss}), from \rqFiveLowLossMedianHours{} hours for losses below \$10,000 to \rqFiveHighLossMedianHours{} hours for losses of at least \$10 million.
The incident-level correlation between loss and delay is weak (Spearman's $\rho=\rqFiveLossRho$, $p=\rqFiveLossP$).

\textit{Vulnerability and delay.} Fig.~\ref{fig:rq5-delay-distribution}(\subref{fig:rq5-delay-vulnerability}) compares nine categories.
Input validation has the shortest median reporting delay (\rqFiveInputMedianHours{} hours) and access control the longest (\rqFiveAccessMedianHours{} hours).

\resultslot{5}{Public records usually appear within hours: the median interval is \rqFiveMedianHours{} hours and \rqFiveWithinDayPercent\% incidents are reported  within 24 hours.
Median delays decrease across higher loss bands.}
\endgroup
\section{Discussion}
\label{sec:discussion}

We discuss lessons learned and threats to validity.

\subsection{Lessons Learned}

\textbf{Prevention: target business rules and authorization.}
From 2020 to 2026, reentrancy fell from \rqTwoReentrancyEarlyPercent\% to \rqTwoReentrancyLastPercent\% of classified incidents and price oracle manipulation from \rqTwoOracleEarlyPercent\% to \rqTwoOracleLastPercent\%, while business logic (\rqTwoBusinessLogicPercent\%) and access control (\rqTwoAccessControlPercent\%) lead overall (RQ2).
Business-logic and access-control flaws violate application-specific rules that generic code patterns do not capture.
Researchers can express these rules as security properties and use property-based fuzzers to search for transaction sequences that violate them~\cite{grieco2020echidna}.

While our study cannot establish why the shift occurred, it  is likely because reentrancy is a well-understood code pattern: standard guards such as ReentrancyGuard and widely used analyzers detect its common forms.
Price oracle manipulation may have declined as protocols adopted time-weighted and decentralized price feeds that resist single-transaction manipulation.
In contrast, business-logic and access-control flaws violate rules specific to each application, such as who may call a function or how rewards accrue, which generic tools cannot check without a specification.
Further, Chaliasos et al.~\cite{chaliasos2024tools} find that existing security tools rarely detect such flaws in practice.
Checking them requires application-specific rules.

\textbf{Developers: plan for loss, not only frequency.}
Price oracle manipulation ranks third by incident count but has the highest median reported loss (\$\rqTwoLossOracleMedianK{},000) among the four most frequent categories (RQ2), and losses are heavy-tailed (RQ1).
Incident frequency alone is therefore a poor guide to where controls matter most.
Developers can limit damage from a failed check with borrowing or withdrawal limits, separate asset pools, and pausable functions.
Developers can assess how well each of these controls limits damage by replaying attack scenarios.

\textbf{Response: use public reports to guide mitigation.}
Even for losses of at least \$10 million, the median delay to the earliest \xlogo{} report is \rqFiveHighLossMedianHours{} hours (RQ5).
To prevent initial losses, defenders must identify attacks and intervene before the transactions that would cause those losses execute.
Preventive defenses can act on pending transactions or newly deployed exploit contracts, as transaction imitation and preemptive rescue do~\cite{qin2023imitation,shou2024backrunner}, and must be evaluated using only evidence available before execution.
Private submissions can hide transactions from public observers, so pre-execution defenses also depend on access to transaction evidence and cooperation with block builders~\cite{lyu2025private}.

\textbf{Detection: monitor across applications.}
In 77.4\% of classified incidents, attack transactions contacted at least two applications on the same chain, most often exchanges such as PancakeSwap and Uniswap, lending services such as Aave, and oracles such as Chainlink (RQ3). In Sentiment, the inconsistent state was in Balancer, while the damage occurred in Sentiment. A detector that inspects only the victim's contracts therefore misses the cross-application state that many exploits depend on. Detectors should include the contacted services' state and call ordering, such as price reads and pool balances, when they analyze a transaction.

\textbf{Recovery: trace shared services and sustain evidence.}
Tornado Cash is the leading named service among both funding sources (\rqThreeSourceTornadoCashCount{} incidents) and destinations (\rqThreeDestinationTornadoCashCount{}), with Binance and FixedFloat also among the leading services (RQ4).
These recurring services give responders starting points for tracing funds and identifying the service providers and token issuers to contact.
Because \exactlyOneSourcePercent\% of incidents appear in only one source (Section~\ref{sec:distribution}), maintaining several reporting sources and shared incident identifiers preserves the evidence on which these recovery efforts depend.
\subsection{Threats to Validity}
\label{sec:threats-to-validity}

\textbf{Internal validity.}
Our shared definitions of incident boundaries, vulnerability categories, and other analysis features shape the resulting counts and distributions.
The authors agreed on these definitions, independently analyzed the evidence, and then compared their judgments and resolved disagreements.
Bias embedded in the shared definitions remains across both analyses.
Other empirical incident studies share this dependence on definitions~\cite{zhou2023defi,carpentier2025crime}. 

\textbf{External validity: source selection.}
Public databases and \xlogo{} accounts may preferentially report larger losses and attacks on mainstream chains, shaping the observed distributions of losses, chains, and vulnerabilities.
We combined \incidentDatabaseCount{} databases and \xAccountCount{} \xlogo{} accounts to reduce dependence on any one source, but our findings characterize publicly reported incidents.
Source coverage also grows over time, which may inflate the rising incident-count trend in RQ1, and changes over time in how sources label vulnerabilities may affect the RQ2 trends.
Studies using fewer sources share this reporting bias and have fewer opportunities to recover omitted incidents~\cite{zhou2023defi,carpentier2025crime}.

\textbf{Missing data and analysis subsets.}
Of the \incidentCount{} incidents, \rqTwoNoPrimaryCount{} lack a vulnerability category assignment, \rqOneMissingTimeCount{} lack an attack timestamp, and \rqOneLossExcludedCount{} lack a usable loss estimate.
Unresolved addresses occur among the funding sources of \rqThreeSourceUnresolvedCount{} incidents and the fund destinations of \rqThreeDestinationUnresolvedCount{} incidents.
Subsets may differ across analyses because available evidence can vary by chain, loss size, or public attention.
Each analysis includes every incident that meets its eligibility criteria.
\section{Related Work}
\label{sec:related-work}

\textbf{Incident studies.}
Table~\ref{tab:related-work} compares our study with the four most closely related studies.
Filled, half-filled, and open circles denote direct coverage, partial coverage, and no coverage of a dimension, respectively.
NR means \emph{not reported}.

\begin{table}[!ht]
\centering
\footnotesize
\setlength{\tabcolsep}{3pt}
\renewcommand{\arraystretch}{1.08}
\newcommand{\rwMark}[1]{%
  \begin{tikzpicture}[x=1pt,y=1pt,baseline=-2.5pt,line width=0.3pt]
    \path[use as bounding box] (-3,-3) rectangle (3,3);
    #1
    \draw (0,0) circle[radius=2.35];
  \end{tikzpicture}%
}
\newcommand{\rwFull}{\rwMark{\fill (0,0) circle[radius=2.35];}}
\newcommand{\rwOpen}{\rwMark{}}
\newcommand{\rwHalf}{\rwMark{\fill (90:2.35) arc[start angle=90,end angle=270,radius=2.35] -- cycle;}}
\begin{tabularx}{\columnwidth}{@{}Xccccc@{}}
\toprule
Dimension & \shortstack{Zhou\\\cite{zhou2023defi}} & \shortstack{C.-D.\\\cite{carpentier2025crime}} & \shortstack{TxRay\\\cite{wang2026txray}} & \shortstack{Raza\\\cite{raza2026blockchain}} & \textbf{Ours} \\
\midrule
Incidents / crime events & 181 & 1,141 & 218 & \razaIncidentCount{} & \textbf{\incidentCount} \\
Chains & 2 & NR & 9 & NR & \textbf{\rqOneMainnetChainCount} \\
\midrule
Incident and loss distributions & \rwFull & \rwFull & \rwHalf & \rwFull & \rwFull \\
Victim vulnerabilities & \rwFull & \rwFull & \rwFull & \rwFull & \rwFull \\
Attack interaction range & \rwOpen & \rwOpen & \rwOpen & \rwOpen & \rwFull \\
Funding and destinations & \rwHalf & \rwHalf & \rwHalf & \rwHalf & \rwFull \\
Public-reporting delay & \rwHalf & \rwOpen & \rwOpen & \rwOpen & \rwFull \\
\bottomrule
\end{tabularx}
\caption{Closest studies and how our work differs.}
\label{tab:related-work}
\end{table}

Zhou \etal~\cite{zhou2023defi} characterize DeFi incidents on Ethereum and BNB Smart Chain through a five-layer taxonomy, relating causes to losses, defenses, and attacker funding.
They analyze atomic execution and private submission, trace pre-attack funding, and record protocol disclosure within 20 days.
Carpentier-Desjardins \etal~\cite{carpentier2025crime} classify profit-driven crimes by tactics, actor roles, affected layers, and financial losses.
Their scope includes scams and malicious service providers.
Their flashloan-arbitrage category captures one funding mechanism.

Raza \etal~\cite{raza2026blockchain} study \razaIncidentCount{} blockchain exploits reported from 2020 to 2025, each with at least \$1 million in reported losses.
Their taxonomy covers human risks, off-chain infrastructure vulnerabilities, private-key compromises, and smart contract vulnerabilities.
They analyze incident and loss distributions and audit status, classify flashloan-based exploits, and evaluate five vulnerability-detection tools on a separate contract test suite.
In contrast, our study includes blockchain application attacks regardless of reported loss and distinguishes incidents by the range of their interactions.

TxRay~\cite{wang2026txray} reconstructs root causes of live attacks and generates executable proofs of concept.
Its live evaluation processed 24 alerts and measured the time from alert to diagnosis, while its separate benchmark contains the 218 incidents shown in Table~\ref{tab:related-work}.
Our study is complementary: TxRay diagnoses individual attacks after an alert, whereas we measure the time from an attack to its first public report across incidents and link that delay to victim vulnerabilities, interaction range, funding sources, and fund destinations.

\textbf{Attack mechanisms and financial flows.}
Reentrancy Redux~\cite{liu2025redux} connects callback behavior, functional scope, and attack chronology to reentrancy defenses.
POMABuster~\cite{xi2024pomabuster} detects price oracle manipulation on Ethereum by linking manipulative trades to arbitrage within or across transactions.
BridgeGuard~\cite{wu2025bridgeguard} uses cross-chain execution graphs to analyze bridge attacks, while Qin \etal~\cite{qin2021flashloans} explain how flashloans combine with trading and collateral operations to enable exploits.
Horus~\cite{torres2021horus} detects attacks through trace queries and follows stolen assets.
EthereumHeist~\cite{wu2024heists} characterizes downstream laundering networks, and AMLGuard~\cite{wu2026amlguard} recovers fund-flow paths across DeFi operations.
These studies examine particular mechanisms or trace funds from individual attacks.
We measure which services recur across incidents.

\textbf{Detection and diagnosis.}
Chaliasos \etal~\cite{chaliasos2024tools} compare security-tool coverage with observed attacks and practitioner needs.
TxLucent~\cite{xi2026txlucent} maps a transaction's call traces to a sequence of function names and uses a Transformer to classify the transaction as malicious or benign.
LookAhead~\cite{ren2025lookahead} exploits the interval between adversarial-contract deployment and attack execution, while Lyu \etal~\cite{lyu2025private} examine private transactions and their implications for public-mempool visibility.
GenDetect~\cite{cai2026gendetect} generalizes observed attacks into patterns for detecting imitative attacks, and TraceLLM~\cite{wang2025tracellm} and TracExp~\cite{su2026tracexp} use execution evidence for diagnosis and reproduction.
We measure reporting delay on the \xlogo{} accounts we studied and how often attack transactions span multiple applications.
\section{Conclusion}
\label{sec:conclusion}

We performed a study of blockchain application attacks, 
using \incidentDatabaseCount{} public databases and \xAccountCount{} \xlogo{} accounts, linking the available evidence on victim vulnerabilities, attack execution, funding sources, fund destinations, and public reporting by incident.
Together, the incidents accounted for over \$\rqOneLossWholeBillions{} billion in reported losses.
We find that
(1) the annual shares of reentrancy and oracle manipulation declined overall, while those of business logic and access control rose.
Business logic and access control are also the two most frequent vulnerability categories overall.
(2) The median delay from an attack to its earliest \xlogo{} report is \rqFiveMedianHours{} hours.
Median delays decrease across the five bands of increasing reported loss.
Preventing initial losses requires identifying attacks and intervening before harmful transactions execute. 
(3) Attack transactions frequently involve shared exchanges, lending pools, and oracles, and Tornado Cash leads the rankings of funding sources and fund destinations. 
These observations call for property-based vulnerability discovery, loss-aware design, and intervention before execution.
They also call for detection that spans all applications an attack contacts.


\end{document}